\documentclass[%
 reprint,
 amsmath,amssymb,
 aps,
]{revtex4-2}

\usepackage{color}
\usepackage{float}
\usepackage{graphicx}
\usepackage{dcolumn}
\usepackage{bm}
\usepackage{bbold}
\usepackage{appendix}

\begin{document}

\preprint{APS/123-QED}

\title{Revisiting ``edge states" in photonic time crystals: the role of dispersion}

\author{Bryce Dixon}
 \email{bd369@exeter.ac.uk}
 \author{Calvin M. Hooper}
\author{Ian R. Hooper}%
\author{Simon A. R. Horsley}
\affiliation{%
 Department of Physics and Astronomy, University of Exeter, \\ Stocker Road, Exeter, EX4 4QL, UK 
}%

\date{\today}

\begin{abstract}
An interface between spatially periodic media can support edge states, their presence depending on the value of a topological index.  Previous work has shown the existence of analogous states at \emph{temporal} interfaces between periodically modulated materials, which we refer to as temporal localisations.  Here we revisit the theory of temporal localisations in non--dispersive time--modulated media before extending this to a material with a simple resonant response.  We show that the modifications due to dispersion mean that temporal localisations either require an extreme fine tuning of the input state, or occur within an incomplete band gap, leading to oscillations that do not decay in time.  Both of these findings suggest that experiments should carefully analyse the dispersive response of their system before trying to find these confined states, and that such states are unlikely to exhibit any topological protections.

\end{abstract}

\maketitle


\section{\label{intro} Introduction}

Recent experimental progress examining wave propagation in time-varying media has lead to a flurry of work, where wave effects occurring over space have been given temporal counterparts~\cite{Galiffi_2022, Lustig:18, Asgari:24}.  A \emph{slow} temporal variation of refractive index, for example, sees a wave undergoing `time refraction' \cite{Zhou2020, Bohn:21} where wave--vector is conserved and  the frequency shifts with the refractive index, whereas a \emph{rapid} temporal switch of material parameters leads to `time reflection' \cite{1124533, J_T_Mendonça_2002, Bacot2016, Moussa_2023, Xiao:14}, where counter--propagating positive and negative frequencies are formed after the modulation.
%
%
\begin{figure}
    \centering
    \includegraphics[width=\linewidth]{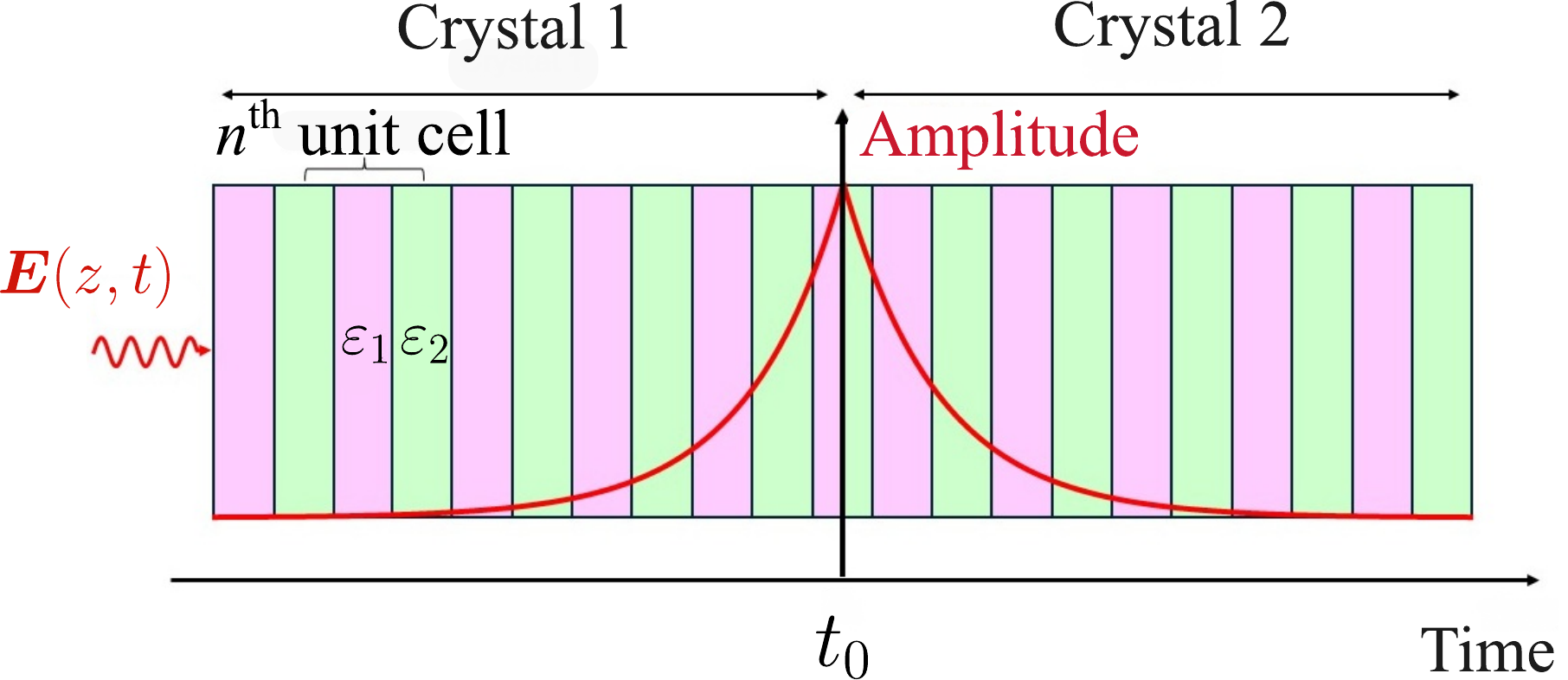}
    \caption{\textbf{Temporal localisation states in non--dispersive media}: The permittivity of a medium is periodically modulated between two values, $\varepsilon_1$ and $\varepsilon_2$, which are independent of frequency.  At a time $t_0$ the phase of the permittivity modulation is shifted by half a period, turning parametric amplification into parametric dissipation and localizing the field in time.  This is a direct analogy to the topologically protected edge states in spatially periodic media.
    \label{fig:system}}
\end{figure}

Despite this equivalence, wave physics in time-varying media is more than a simple translation of well established results.  One of the main differences is the constraint of causality, distinguishing the positive and negative time axes and eliminating the backwards propagating waves which might have been expected from a simple analogy to e.g. reflection from a spatial interface. Causality also implies that material parameters satisfy the Kramers--Kronig relations~\cite{LandauLifshitz1984ECM,Solis2021KK}, which means that all materials have a frequency dependent response, with reactive and dissipative parts linked by a Hilbert transform.  This is in contrast to the behaviour of a wave in space, where spatial dispersion is very often negligible.  This frequency dependence is an essential aspect of e.g. time reflection, where an incident wave is spread over a large range of frequencies~\cite{Gratus2021Temporal}.

Temporal reflection implies the existence of photonic time crystals (PTCs), where---analogous to their spatial equivalent~\cite{PhysRevLett.58.2059, PhysRevLett.58.2486, PhysRevLett.67.2295}---repeated periodic modulation of e.g. the permittivity leads to repeated temporal reflection, which gives rise to a band structure in momentum (wave--vector), rather than energy (frequency).  Again, causality makes the meaning of this band structure different from spatial crystals.  A momentum bandgap in a time crystal indicates the onset of parametric amplification, where the wave amplitude grows exponentially in time \cite{1138637, 8434236, Koutserimpas:22}. 

As noted in previous work, the modes of a PTC have a topological structure \cite{Lustig:18, hwhz-ckvc}, which determines the existence of temporal localisations (see Fig. \ref{fig:system}).  In this paper, we refer to the temporal analogue of spatial edge states as `temporal localisations.' This is to separate these phase sensitive parametrically growing and decaying modes from the traditionally understood spatial edge states. These localisations are the subject of this paper.  In both spatial and temporal crystals~\cite{PhysRevX.4.021017, Lustig:18, hwhz-ckvc}, a quantised topological (Zak~\cite{PhysRevLett.62.2747}) phase can be assigned to each energy (or momentum) pass band.  At an interface between temporally consecutive PTCs with common bandgaps, but different topological indices, temporally localised states exist, irrespective of the details of the interface.  In PTCs these manifest as a parametric amplification of the incident wave leading up to the interface, becoming parametric decay after the interface.  Fig. \ref{fig:system} shows a schematic of the typical set up, where an abrupt modulation of a non--dispersive permittivity is assumed.  There are some important differences between temporal localisations and spatial edge states.  One is the ubiquity of dispersion in time--varying media, which is the subject of this paper.  Another is the lack of any meaningful concept of termination in a PTC.  In space, it is possible to engineer an interface between a periodic medium and an impenetrable one, which supports an edge state.  There is no obvious equivalent to this in the time domain.

In previous work, dispersive effects were largely ignored, the material being assumed to react instantaneously to the electromagnetic field.  However, in the experimental platforms for time--varying media developed to date this is rarely a good approximation~\cite{Hooper2025Eigenchannels,Tirole2022Saturable,Lustig2023TimeRefraction,Wen2020Asymmetric} (although for rapid switching at low frequencies it has been successfully applied~\cite{Moussa_2023}).  Neglecting dispersion ignores frequency splitting effects that arise due to the dynamics of the material (e.g. previous work has considered a time--varying Lorentzian dispersive response~\cite{Solis:21, Dixon_2026}).  This is particularly important in the case of temporal localisations, as these additional bands change both the topological analysis and the potential decay channels for a localised state state subject to a perturbation.  Here, we firstly re--examine the existence of topologically protected localised states in time--varying media, before expanding the analysis to driven dispersive media, determining the conditions for the existence of equivalent temporal topological localisations in dispersive PTCs.  We find the localised states present in these systems are unlikely to be topologically protected and require finely tuned input fields, suggesting that experimental applications would be exceedingly difficult.
%
%
\section{Temporal localisations in non--dispersive, temporally modulated media}
%
%
\begin{figure}
    \centering
    \includegraphics[width=\linewidth]{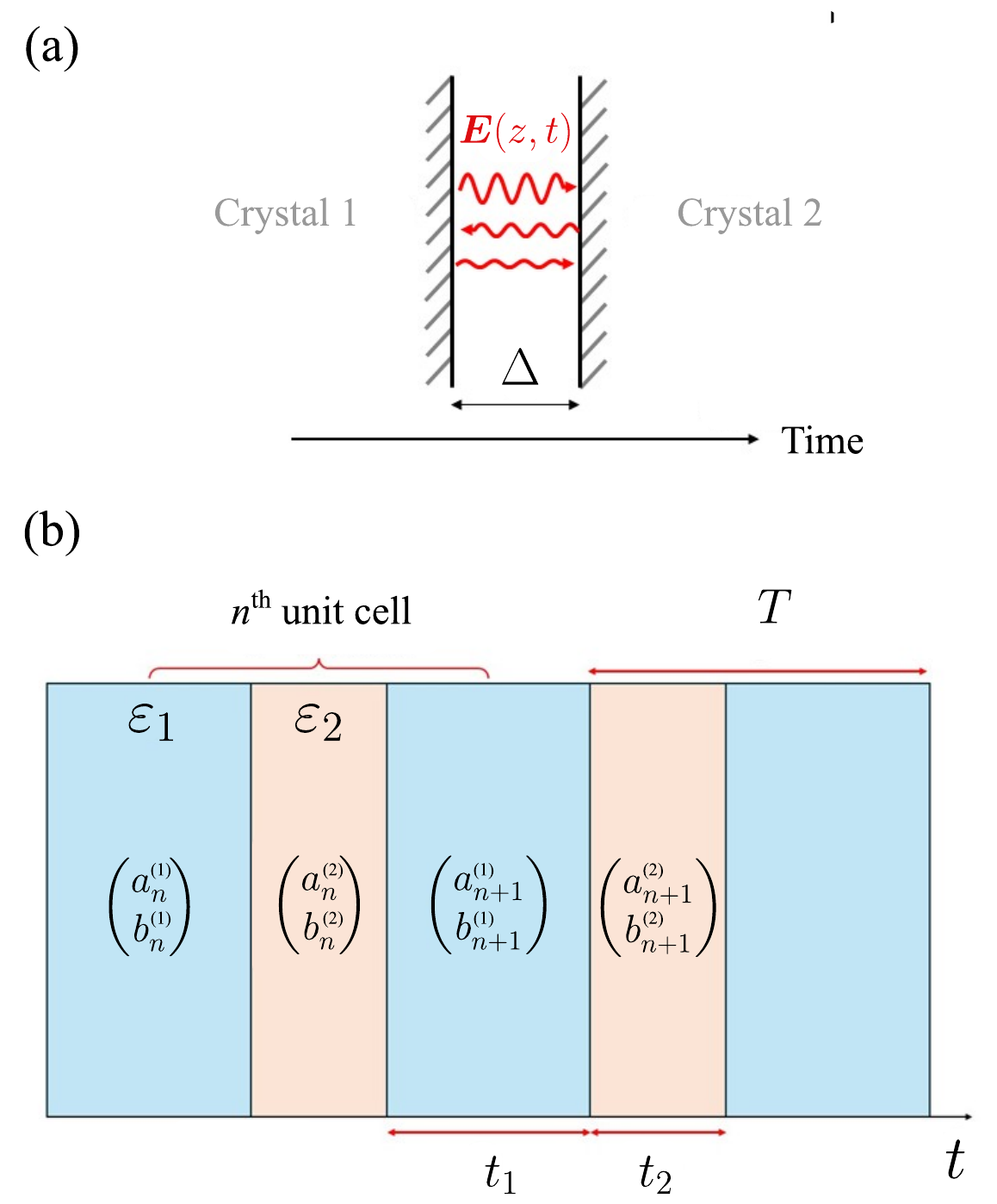}
    \caption{\textbf{Temporally localised states as a cavity resonance:}  a) Temporal localisations can be considered as the $\Delta\to0$ limit of a cavity resonance.  As shown in the diagram, we can consider the sum of positive and negative frequency waves between a pair of periodic modulations as being equivalent to the counter--propagating waves `bouncing' within a spatial cavity.  Assuming the wave is in a momentum band gap of both crystals, when the `reflection coefficients' at the interfaces have opposite signs, we obtain a confined state in the $\Delta\to0$ limit.  This is a temporally localised state. b) Notation used for transfer matrix analysis of a non--dispersive PTC.  At time $t=0$, the system starts in the $n=0$th unit cell so the permittivity is $\varepsilon_1$. After a period of $t=t_1/2$, the permittivity becomes $\varepsilon_2$. $T$ is the total period of one unit cell. $a_n^{1,2}$ and $b_n^{1,2}$ represent the forward and backward wave amplitudes in regions 1 and 2, as defined by equation (\ref{fields}).}
    \label{fig:non_disp_system}
\end{figure}
%
%
%
%
%
\subsection{Zak Phases and Reflection Coefficients}

Although Ref.~\cite{Lustig:18} successfully applied the Zak phase to establish the existence of temporal localisations in non--dispersive time--modulated media, it did not discuss the nature of these states in detail.  We now briefly revisit the origin of the link between topology and localised states in time--modulated media, illustrating that the states can be found from either an consideration of the interface as a temporal `cavity', or through the construction of an equivalent Dirac equation.

Consider the situation sketched in Fig.~\ref{fig:non_disp_system}a.  A material is periodically and abruptly modulated in time (`crystal 1') before the modulation ceases ($t=0$) for an interval $\Delta$, then resuming with a different periodic modulation (`crystal 2').  This is analogous to the problem of determining the resonant states of a gap cavity between two mirrors, although in the temporal case the physical interpretation is rather different.  

To look for a temporally localised state, we assume the field decays with increasing time in crystal 2, and with decreasing time in crystal 1, as sketched in Fig.~\ref{fig:system}.  This assumption puts boundary conditions on the field at the temporal interfaces $t\in\left\{0,\Delta\right\}$.  We write these boundary conditions such that the field takes the form $A{\rm e}^{-{\rm i}\omega t}+\Gamma_2 {\rm e}^{-2{\rm i}\omega\Delta} a {\rm e}^{{\rm i}\omega t}$ at $t=\Delta$, and $a{\rm e}^{{\rm i}\omega t}+\Gamma_1 a {\rm e}^{-{\rm i}\omega t}$ at $t=0$ ($a$ arbitrary).  The complex amplitudes $\Gamma_{1}$ and $\Gamma_{2}$ are the temporal analogue of reflection coefficients at the two interfaces, although we note that causality prevents there being any actual backwards-in-time reflection.  Assuming a wave that is a general superposition of positive and negative frequencies $\pm \omega$ and applying the above boundary conditions, we arrive at the condition,
\begin{equation}
    \Gamma_1\Gamma_2{\rm e}^{2{\rm i}\omega\Delta}=1,
\end{equation}
which is formally identical to to the condition for a cavity resonance between two reflecting interfaces, although here it represents the condition for a wave to make the transition between parametric amplification and parametric dissipation.  Taking the limit of a vanishing temporal gap $\Delta\to0$, we arrive at the condition for a temporal localisation:
\begin{equation}
    \Gamma_1\Gamma_2=1.
    \label{reflection}
\end{equation}
In lossless media this condition can only be fulfilled in a bandgap of the PTC.

To see this---as illustrated in Fig.~\ref{fig:non_disp_system}---we describe propagation through the PTC in terms of a two--component vector of amplitudes $(a_{n}^{(\alpha)},b_{n}^{(\alpha)})^{\rm T}$, with e.g. the displacement field amplitude given in each region by
\begin{equation}
    D(t)=a_{n}^{(\alpha)}{\rm e}^{-{\rm i}\omega_{\alpha}t}+b_{n}^{(\alpha)}{\rm e}^{{\rm i}\omega_{\alpha}t},\label{fields}
\end{equation}
which obeys
\begin{equation}
    \frac{{\rm d}^2D(t)}{{\rm d}t^2}+\frac{c^2k^2}{\varepsilon_{\alpha}}D(t)=0\label{eq:time-helmholtz}
\end{equation}
with $\omega_{\alpha}=c k/\sqrt{\varepsilon_{\alpha}}$ the angular frequency of the wave, $k$ the wavenumber (momentum), and each region of the PTC has permittivity $\varepsilon_{\alpha}$.  The complex amplitudes $a_{n}^{(\alpha)}$ and $b_{n}^{(\alpha)}$ in different periods of the PTC are be related to one another via a transfer matrix $M$~\cite{yeh1988optical}
\begin{equation}
    \begin{pmatrix}
        a_{n+1}^{(\alpha)} \\ b_{n+1}^{(\alpha)}
    \end{pmatrix} = 
    \begin{pmatrix}
        M_{11} & M_{12} \\
        M_{21} & M_{22}
    \end{pmatrix} 
    \begin{pmatrix}
        a_n^{(\alpha)} \\ b_n^{(\alpha)}
    \end{pmatrix} = M \begin{pmatrix}
        a_n^{(\alpha)} \\ b_n^{(\alpha)}
    \end{pmatrix}.\label{eq:transfer-matrix}
\end{equation}
The eigenvectors of the transfer matrix are defined via
\begin{equation}
    M\left(\begin{matrix}u_{1}\\u_{2}\end{matrix}\right)={\rm e}^{-{\rm i}\Omega T}\left(\begin{matrix}u_{1}\\u_{2}\end{matrix}\right)\label{floquet},
\end{equation}
where $\Omega$ is the Floquet frequency, defining the dispersion relation of the PTC, and $T$ is the temporal periodicity of the material modulation.

\paragraph*{General properties of the temporal transfer matrix:} The material is lossless, so the complex conjugate of the displacement field (\ref{fields}) is also a solution of Maxwell's equations (\ref{eq:time-helmholtz}).  As complex conjugation interchanges positive and negative frequency amplitudes, it must be that if we take the complex conjugate of the transfer matrix and interchange the amplitudes $a_{n}^{(\alpha)}$ and $b_{n}^{(\alpha)}$ in Eq. (\ref{eq:transfer-matrix}), the transfer matrix will be unchanged, i.e. $M=\sigma_x M^{\ast} \sigma_x$, with $\sigma_x$ the usual Pauli matrix.  Applying this symmetry to the eigenvalue relation (\ref{floquet}) we find
\begin{equation}
    \sigma_x M^{\ast}\sigma_x \sigma_x\left(\begin{matrix}u_{1}^{\ast}\\u_{2}^{\ast}\end{matrix}\right)=M\sigma_{x}\left(\begin{matrix}u_{1}^{\ast}\\u_{2}^{\ast}\end{matrix}\right)=\left({\rm e}^{-{\rm i}\Omega T}\right)^{\ast}\sigma_{x}\left(\begin{matrix}u_{1}^{\ast}\\u_{2}^{\ast}\end{matrix}\right).\label{eq:symmetry}
\end{equation}
Taking the complex conjugate of any eigenvector defined via (\ref{floquet}) and swapping its components thus either results in a \emph{separate} eigenvector (the new eigenvalue being conjugate to the old), \emph{or} returns the same eigenvector, when the eigenvalue is real.
%
%
\begin{figure}
    \centering
    \includegraphics[width=\linewidth]{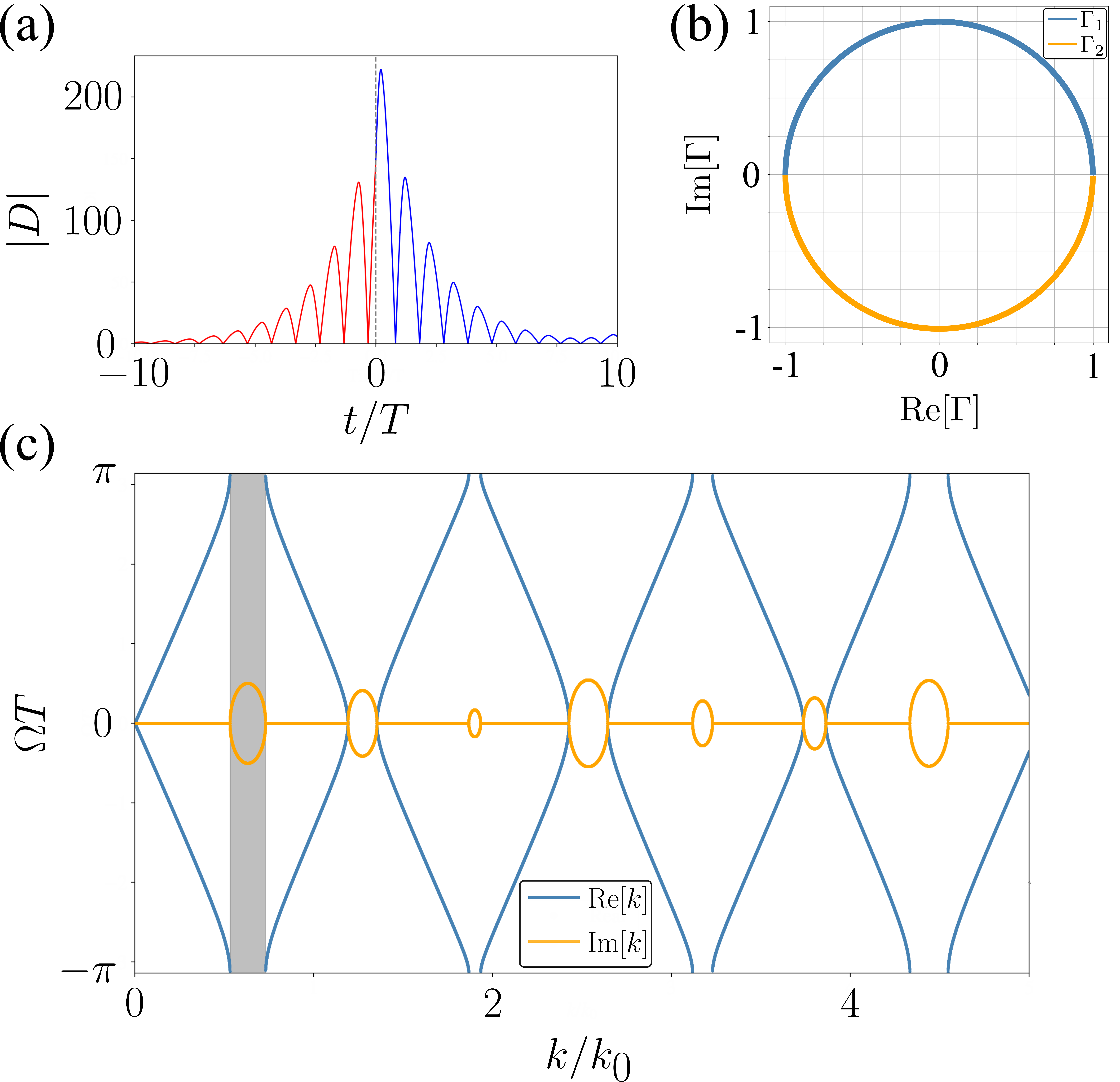}
    \caption{\textbf{Temporally localised states in non--dispersive media:}  (a) A temporal localisation found using the transfer matrix method described in the text, within the band gap shown in grey in panel c. (b)  The temporal `reflection' coefficients in the band gap of the two crystals shown in Fig.~\ref{fig:system}, relatively shifted by half a modulation period, showing that they are each constrained to lie on one half of the unit circle (which side of the circle is quantified by the topological invariant (the Zak phase)). (c) Dispersion diagram of the PTC, with $k_0=\frac{2\pi}{cT}$ and $\Omega$ the Floquet frequency.  In all cases we have the time modulation of the material ranging between $\varepsilon_1=3$ and $\varepsilon_2=1$.}
    \label{fig:dispersion}
\end{figure}

Another important property of the governing equation (\ref{eq:time-helmholtz}) is that it conserves the Wronskian~\cite{morse1953methods}. For any two solutions $D_1$ and $D_2$, the quantity $W=D_1\partial_t D_2-D_2\partial_t D_1$ is constant in time, $\partial_t W=0$.  Substituting in expression (\ref{fields}) for the two solutions and using the transfer matrix to advance the field to the next unit cell, the conservation of the Wronskian implies the transfer matrix obeys $\sigma_{y}=M^{\rm T}\sigma_{y}M$, where $\sigma_{y}$ is again the Pauli matrix, which results in
\begin{equation}
    \left(\begin{matrix}M_{11}&M_{21}\\M_{12}&M_{22}\end{matrix}\right)\left(\begin{matrix}0&-{\rm i}\\{\rm i}&0\end{matrix}\right)\left(\begin{matrix}M_{11}&M_{12}\\M_{21}&M_{22}\end{matrix}\right)={\rm det}[M]\sigma_{y}=\sigma_{y}\label{eq:determinant},
\end{equation}
such that the transfer matrix has unit determinant, a property usually associated with reciprocity in spatially inhomogeneous media.  Combining equations (\ref{eq:symmetry}) and (\ref{eq:determinant}) we can see that the eigenvalues of the transfer matrix always come in reciprocal pairs.  These are either unimodular and complex conjugates of each other (propagating solutions), or real valued (amplification/dissipation).  Therefore, in a band gap of a PTC where the eigenvalues are real, the Floquet eigenvectors of the transfer matrix obey $(u_{1},u_{2})=(u_{1}^{\ast},u_{2}^{\ast})\sigma_x$, implying that the components can be chosen to be conjugates of one another, $u_{1}=u_{2}^{\ast}$.

\paragraph*{Existence of temporal localisations:}  At an interface between PTCs it is possible to get temporally confined modes, analogous to edge states confined between spatially periodic media.  Again, the analogy is not as simple as we might think.  In space, the boundary conditions are that energy is outgoing at infinity, while in time we have causal boundary conditions.  A modulation of a system in time can only change the field \emph{after} the modulation.  In the context of temporal localisations this means that, leading up to the interface, we have a wave undergoing parametric amplification (see Fig.~\ref{fig:system}) and after switching to a second modulation scheme, \emph{in general the field will continue to be amplified}.  The temporal localisation represents a special situation where the amplification is reversed.  This is very different from the spatial case, where outgoing boundary conditions imply that the field \emph{must} decay on both sides of the interface.  In the spatial case there is generally no supported mode, except at particular frequencies. 

We now consider propagation of the wave in the temporal gap sketched in Fig. \ref{fig:non_disp_system}a.  The symmetries of the eigenvector components in a band gap discussed in the previous section tell us the form of the temporal `reflection coefficients', $\Gamma_{1}$ and $\Gamma_{2}$ appearing in Eq. (\ref{reflection}).  As just discussed, the amplitudes of the counter--propagating waves can be chosen as equal in amplitude, but complex conjugates of each other within the band gap ($u_{1}=u_{2}^{\ast}$).  By continuity of $D$ and $\partial_t D$ at the temporal interfaces, this tells us that the `reflection coefficients' are unimodular: $\Gamma_1 = {\rm e}^{{\rm i}\phi_1}$ and $\Gamma_{2}={\rm e}^{{\rm i}\phi_2}$.  The earlier condition for a temporally localised state (\ref{reflection}) thus requires two crystals with `reflection' phases of opposite sign:
\begin{align}
    &\Gamma_{1}\Gamma_{2}={\rm e}^{{\rm i}(\phi_1+\phi_2)}=1\nonumber\\
    \to\,&\phi_1 = -\phi_2.\label{eq:edge-state-phase}
\end{align}
This is the condition for the existence of a temporally localised state.  It has a simple physical interpretation: the mode in the first crystal must be the time reverse of the mode in the second crystal, we are simply undoing the parametric amplification process with the shift in material modulation.  Nevertheless, for a general time modulation, there is no simple criterion telling us when a given pair of modulations will satisfy (\ref{eq:edge-state-phase}).

For the special case where the time modulation of the material parameters has inversion symmetry around the centre of a single modulation period, the transfer matrix has an additional symmetry to the those given in Eqns. (\ref{eq:symmetry}) and (\ref{eq:determinant}).  As the inverse of the transfer matrix governs reverse propagation through a time period $T$, inversion symmetry implies that swapping the sign of the frequency and inverting the transfer matrix leaves it unchanged,
\begin{equation}
    \sigma_x M^{-1}\sigma_{x}=M\to(\sigma_xM)^2=1_{2}\label{eq:inversion-symmetry}.
\end{equation}
This symmetry tells us that $\sigma_{x}M$ is a $2\times2$ square root of the identity matrix.  Combining all three of symmetries (\ref{eq:symmetry}), (\ref{eq:determinant}), and (\ref{eq:inversion-symmetry}), constrains the transfer matrix to the following form 
\begin{equation}
    M=\left(\begin{matrix}\cosh(\theta){\rm e}^{{\rm i}\psi}&{\rm i}\sinh(\theta)\\-{\rm i}\sinh(\theta)&\cosh(\theta){\rm e}^{-{\rm i}\psi}\end{matrix}\right),\label{eq:transfer-matrix-inversion}
\end{equation}
where $\theta\in(-\pi,\pi]$ and $\psi\in(-\pi,\pi]$ parametrize the matrix.  The eigenvectors of Eq. (\ref{eq:transfer-matrix-inversion}) are then
\begin{equation}
    \left(\begin{matrix}u_{1}\\u_{2}\end{matrix}\right)=N\left(\begin{matrix}-\sinh(\theta)\\\cosh(\theta)\sin(\psi)\pm{\rm i}[\cosh^{2}(\theta)\cos^{2}(\psi)-1]^{1/2}\end{matrix}\right).\\\label{eq:eigenvector-inversion}
\end{equation}
with eigenvalues $\exp(-{\rm i}\Omega T)=\cosh(\theta)\cos(\psi)\pm[\cosh^{2}(\theta)\cos^{2}(\psi)-1]^{1/2}$ and band gaps occurring where $|\cosh(\theta)\cos(\psi)|>1$.  The quantity $N$ is the normalization constant.  Eq. (\ref{eq:eigenvector-inversion}) tells us that, within a band gap, component $u_2$ has an imaginary part with a fixed sign that depends on whether the mode grows or decays in time, and $u_{1}$ is real, with a sign fixed by the sign of $\theta$.  

The relative phase between the two components $u_1$ and $u_2$, is thus either ${\rm arg}[u_{1}/u_{2}]\in[0,\pi]$ or ${\rm arg}[u_{1}/u_{2}]\in[-\pi,0]$ depending on the nature of the mode and the sign of $\theta$.  Therefore---as discussed above---enforcing the boundary conditions on the temporal interfaces shown in Fig. \ref{fig:non_disp_system}, the phases of $\Gamma_{1}$ and $\Gamma_{2}$ appearing in the governing formulae for the temporal localisation (\ref{eq:edge-state-phase}), where the mode switches from growing to decaying, are fixed by the sign of the parameter $\theta$ in the two crystals.  Importantly, $\theta$ \emph{cannot} change sign within a band gap, for it requires $u_1$ to vanish in Eq. (\ref{eq:eigenvector-inversion}), which from the symmetry (\ref{eq:symmetry}) is impossible in a gap.  Therefore band gaps come in two kinds, with the phase of the temporal `reflection' coefficients either in $[0,\pi]$ or $[-\pi,0]$.  \emph{From the defining equation (\ref{eq:edge-state-phase}), a temporal localisation can only exist in a shared band--gap between two crystals where $\theta$ has a different sign}.  Fig.~\ref{fig:dispersion}b shows the `reflection' coefficients of two semi--infinite temporal crystals with their unit cell shifted by half a period, showing that for the band gap shown in Fig.~\ref{fig:dispersion}b, $\Gamma_1$ and $\Gamma_2$ are constrained to lie on opposite sides of the unit circle, which guarantees the existence of the localised state shown in Fig.~\ref{fig:dispersion}a.

\paragraph*{Topology and the Zak phase:} So far we have reached the same conclusion as the topological arguments presented previously in e.g. Refs.~\cite{Lustig:18,PhysRevX.4.021017}: wave--vector band gaps come in two types, here labelled as ${\rm sign}[\theta]=\pm1$, with $\theta$ parametrizing the transfer matrix (\ref{eq:inversion-symmetry}).  This sign cannot be changed without closing the band gap, and a temporally localised state can only be supported provided that we have an interface between two media where ${\rm sign}[\theta]$ is different.  Such states are thus robust to all changes in time modulation that neither break the time--reversal symmetry of the periodic modulation, nor close the band gap.

Although not often described as such, the typical characterization of the sign of the parameter $\theta$ is to compute the Zak phase~\cite{PhysRevLett.62.2747}, which is the Berry phase~\cite{berry1984quantal} for adiabatic transport of the state vector across the Brillouin zone.  This quantity is a topological invariant; in this case a quantity that cannot be changed through any continuous change that neither breaks inversion symmetry nor closes band gaps.  Using the eigenvectors of the transfer matrix (\ref{eq:eigenvector-inversion}) we define the Zak phases of the bands as
\begin{equation}
    \Theta_m^{\rm Zak} = {\rm i} \int_{-\frac{\pi}{T}}^{\frac{\pi}{T}}{\rm d}\Omega \left(\begin{matrix}u_{1}^{\ast}&u_{2}^{\ast}\end{matrix}\right)\frac{{\rm d}}{{\rm d}\Omega}\left(\begin{matrix}u_{1}\\u_{2}\end{matrix}\right),
    \label{Zak}
\end{equation}
where $m$ denotes the band and $\Omega$ is the Floquet frequency computed from the transfer matrix $M$.  Writing the vector components in terms of an amplitude and phase, e.g. $u_{1}=|u_{1}|\exp({\rm i}\,{\rm  arg}[\phi_1])$, and assuming the vector is normalized $|u_1|^2+|u_2|^2=1$, the Zak phase evaluates to
\begin{align}
    \Theta_m^{\rm Zak}&=-\int_{-\pi/T}^{\pi/T}\left[|u_{1}|^2\frac{{\rm d}\,{\rm arg}[u_1]}{{\rm d}\Omega}+|u_{2}|^2\frac{{\rm d}\,{\rm arg}[u_2]}{{\rm d}\Omega}\right]{\rm d}\Omega.\nonumber\\
    &=-\int_{-\pi/T}^{\pi/T}|u_{2}|^2\frac{{\rm d}\,{\rm arg}[u_2]}{{\rm d}\Omega}{\rm d}\Omega,\label{eq:Zak-result}
\end{align}
where in the second line we imposed the phase convention that the first component of the vector is always real and positive, ${\rm arg}[u_1]=0$.
%
%
\begin{figure*}
    \centering
    \includegraphics[width=\linewidth]{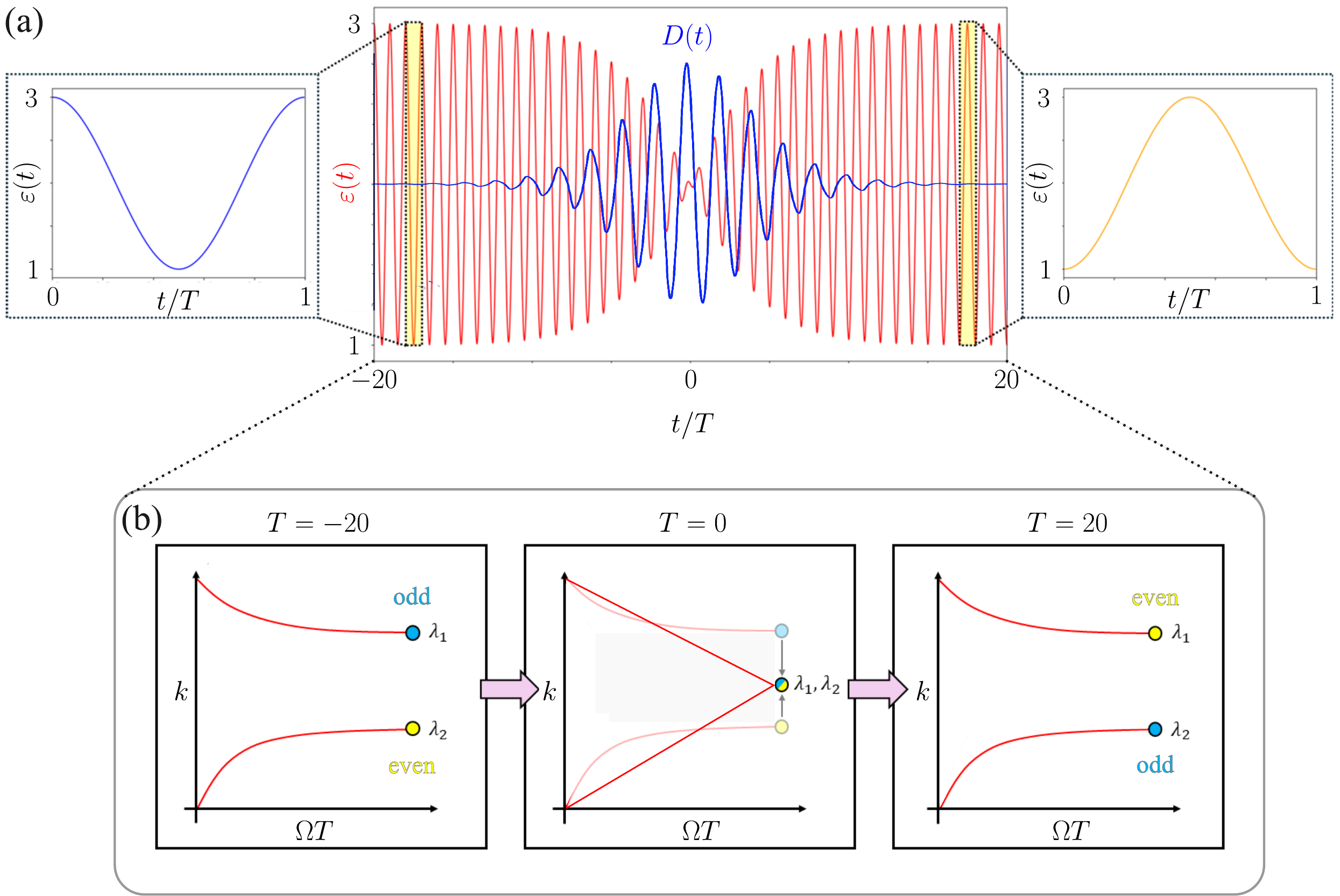}
    \caption{\textbf{Dirac theory for periodically modulated media:} (a)  We take a sinusoidal temporal modulation of the permittivity between the values $1$ and $3$ that shifts by half a period over 40 modulation periods.  As shown on the far left and far right of the plot, the final permittivity profile is identical to the initial one, with a half period shift. In the middle panel we overlay the time evolution of the displacement field $D(t)$ for the temporal localisation predicted in Eq. (\ref{eq:jr-edge-state}), here verified using the transfer matrix method.  The localisation occurs at a wave--vector close to the middle of the gap, $k=0.5184743 (k_1+k_2)$, where $k_1$ and $k_2$ are the values of the wave--vector at the edges of the band gap.  (b)  Schematic representation of the change in band structure as the temporal modulation changes from crystal 1 to crystal 2.}
    \label{fig:eps}
\end{figure*}

Within the pass band of the time crystal, where $\cosh(\theta)\cos(\psi)<1$, the eigenvector (\ref{eq:eigenvector-inversion}) has real valued components.  Therefore ${\rm arg}[u_2]$ is either $0$ or $\pi$, depending on whether $\theta$ is positive or negative.  This means that ${\rm d}\arg[u_2]/{\rm d}\Omega=0$ everywhere, except where $\sinh(\theta)$ passes through zero.  For the negative sign choice in (\ref{eq:eigenvector-inversion}) $|u_2|^2=1$ at this point, whereas for the positive sign choice, $|u_2|^2=0$.  Thus---from Eq. (\ref{eq:Zak-result})---for every value of the wave--vector in a pass band where $\sinh(\theta)=0$, the Zak phase jumps by $\pi$.  As a consequence, recording the Zak phase in each crystal shown in Fig.~\ref{fig:non_disp_system}, for every pass band up to the gap of interest, we can track the number of times that $\sinh(\theta)$ changes sign and thus determine the existence of a temporal localisation.  Physically this is the number of times that the coupling between positive and negative frequencies in the time crystal vanishes~\cite{pachecopena2020antireflection}.  This establishes the link between the existence of temporal localisations and the Zak phase in non--dispersive media.

\subsection{Effective Dirac Equation}

An alternative perspective on the topological nature of temporal localisations in PTCs is provided by an equivalence between Eq. (\ref{eq:time-helmholtz}) and the one dimensional Dirac equation.  Here the argument is based on the opposite regime to that used in the previous section: rather than an abrupt interface between modulated media, we imagine an adiabatic transition between different PTCs, as sketched in Fig.~\ref{fig:eps}a.

To formalize the time dependence we introduce two timescales, the `fast' timescale $\tau=t/T$ which varies by order unity on the scale of a single modulation period, and the `slow' timescale $\xi=t/T_M$ which varies on the scale of a much longer time $T_M$ over which the modulation changes character. The permittivity is written as a function of these two timescales $\varepsilon(\tau,\xi)$ and the governing equation for the displacement field (\ref{eq:time-helmholtz}) becomes
\begin{equation}
\left[\frac{\partial^{2}}{\partial\tau^2}+\eta^2\frac{\partial^{2}}{\partial\xi^2}+2\eta\frac{\partial^2}{\partial\tau\partial\xi}+\frac{\omega_k^2}{\varepsilon(\tau,\xi)}\right]D=0,\label{eq:governing}
\end{equation}
where $\omega_{k}=c k T$ and $\eta=T/T_M\ll1$.  We now look for an approximate solution to this equation in a shared band gap of the asymptotic forms of the time modulation.  Note that, at the Brillouin zone boundary the boundary conditions on the field are that $D(t+T)=\pm D(t)$ and, given that the wave equation (\ref{eq:time-helmholtz}) has real coefficients, the displacement field can be taken as real valued.  Assuming that the periodic modulation is inversion symmetric in a unit period, the solutions $D$ are thus either even or odd functions of time at the zone boundary.

Dropping terms of order $\eta^2$ and expanding the displacement field as a sum of an even function $D_{\rm e}$ and odd function $D_{\rm o}$
\begin{equation}
    D(\tau,\xi)=c_{\rm e}(\xi)D_{\rm e}(\tau)+c_{\rm o}(\xi)D_{\rm o}(\tau)\label{eq:dirac-expansion},
\end{equation}
the governing equation (\ref{eq:governing}) becomes
\begin{multline}
    \left[2\eta v\sigma_{y}{\rm i}\frac{{\rm d}}{{\rm d}\xi}+\frac{\omega^2_k(\lambda_{\rm e}-\lambda_{\rm o})}{2}\sigma_z\right]\left(\begin{matrix}c_{\rm e}\\c_{\rm o}\end{matrix}\right)\\=\left(1-\omega_k^2\frac{\lambda_{\rm e}+\lambda_{\rm o}}{2}\right)\left(\begin{matrix}c_{\rm e}\\c_{\rm o}\end{matrix}\right),\label{eq:dirac-1}
\end{multline}
where the two equations arise from taking an inner product of (\ref{eq:governing}) with $D_{\rm e}$ and $D_{\rm o}$ respectively and using the parity of these functions to determine which integrals are zero.  The functions are normalized such that $\int_{0}^{1}{\rm d}\tau(\partial_{\tau}D_{\rm e,o})^2=1$ and we have defined
\begin{align}
    v&=\int_0^{1}D_{\rm e}(\tau)\frac{\partial D_{\rm o}(\tau)}{\partial\tau}{\rm d}\tau\nonumber\\
    \lambda_{\rm e,o}(\xi)&=\int_{0}^{1}\frac{1}{\varepsilon(\tau,\xi)}D^{2}_{\rm e,o}(\tau){\rm d}\tau.\label{eq:v-lambda-def}
\end{align}
Equation (\ref{eq:dirac-1}) has the same form as the one dimensional Dirac equation~\cite{thaller1992dirac}, with $v$ the equivalent of the velocity, the difference in the averaged permittivity $\lambda_{\rm e}-\lambda_{\rm o}$ proportional to the particle mass, and $1-\omega_k^2(\lambda_{\rm e}+\lambda_{\rm o})/2$ the energy.  As is evident in the definitions (\ref{eq:v-lambda-def}), this equivalent mass and energy vary with the slow timescale $\xi$.  There is a band gap in the dispersion relation for massive particles, where the rest mass energy exceeds the total energy.  This is the equivalent of the band gap in our modulated medium.

The temporal localisations discussed in the previous section are the equivalent of the Jackiw--Rebbi states~\cite{jackiw1976solitons} of the one--dimensional Dirac equation (\ref{eq:dirac-1}), where the total energy of the particle equals zero and the mass changes sign as a function of the coordinate (here the dimensionless time $\tau$).  To find these states in our case, we write the inverse permittivity so that it shifts by half a period as we advance the slow time coordinate
\begin{equation}
    \frac{1}{\varepsilon(\tau,\xi)}=e(\tau)+\beta(\xi)[e(\tau+1/2)-e(\tau)]\label{eq:eps-inv-def},
\end{equation}
where, to shift the phase by half a period we can use any function $\beta$ that tends to zero as $t\to-\infty$ and unity as $t\to+\infty$. The function $e(\tau)$ is the periodic modulation of the inverse permittivity, with inversion symmetry in the unit period $\tau\in[0,1]$.  Inserting (\ref{eq:eps-inv-def}) into the definition of $\lambda_{\rm e,o}$ in Eq. (\ref{eq:v-lambda-def}) we have
\begin{align}
    \lambda_{\rm e}(\xi)&=\lambda_{\rm e}(-\infty)+\beta(\xi)\,\Delta\lambda\nonumber\\
    \lambda_{\rm o}(\xi)&=\lambda_{\rm o}(-\infty)-\beta(\xi)\,\Delta\lambda,\label{eq:lambda-values}
\end{align}
where $\Delta\lambda=\lambda_{\rm o}(-\infty)-\lambda_{\rm e}(-\infty)$ and we've assumed that our even/odd basis function are interchanged after a shift by half a period, $D_{\rm e}(\tau+1/2)=\pm D_{\rm o}(\tau)$.  Inserting the result (\ref{eq:lambda-values}) into the one dimensional Dirac equation (\ref{eq:dirac-1}), we find that the `energy' is independent of position and the Jackiw--Rebbi state occurs where
\begin{equation}
    \omega_k=ckT=\pm\sqrt{\frac{2}{\lambda_{\rm e}(-\infty)+\lambda_{\rm o}(-\infty)}}\label{eq:edge-dispersion}
\end{equation}
at which point in the dispersion relation the Dirac equation (\ref{eq:dirac-1}) becomes of a massless form
\begin{equation}
    \left[2\eta v\sigma_{y}{\rm i}\frac{{\rm d}}{{\rm d}\xi}+\omega_k^2\Delta\lambda\left(\beta(\xi)-\frac{1}{2}\right)\sigma_z\right]\left(\begin{matrix}c_{\rm e}\\c_{\rm o}\end{matrix}\right)=0.
\end{equation}
This equation has Jackiw--Rebbi edge--state solutions
\begin{equation}
    \left(\begin{matrix}c_{\rm e}\\c_{\rm o}\end{matrix}\right)=\frac{1}{\sqrt{2}}\left(\begin{matrix}1\\\pm1\end{matrix}\right)\exp\left(\mp\frac{\omega_k^2\Delta\lambda}{2\eta v}\int^{\xi}{\rm d}x\,\left[\beta(x)-\frac{1}{2}\right]\right).\label{eq:jr-edge-state}
\end{equation}
This is a temporally confined state, provided that exponential in Eq. (\ref{eq:jr-edge-state}) is negative.  However, we should note that unlike spatial interface modes, \emph{there is no boundary condition requiring that the field asymptotically decay}: an ``anti--localisation'', where the field reaches a \emph{minimum} at the interface is a valid solution in the time domain.  The numerical determination of a temporal localisation is shown in Fig.~\ref{fig:eps}a.  Note that the temporally confined localisation state is an equal superposition of the even and odd basis functions and will always exist, provided that the exponent is negative and $\beta$ increases from $0$ to $1$ with increasing $\xi$, whatever the functional form of $\beta(\xi)$.  Again, as described in the previous section, all that is necessary is that $\beta(\xi)-\frac{1}{2}$ passes through zero an odd number of times, points at which the band gap in the PTC closes.  Each closure of the band gap swaps the parity of the modes in the PTC, which---as discussed in the previous section---is equivalent to a change in sign of $\sinh(\theta)$ in Eq. (\ref{eq:transfer-matrix-inversion}) (see Fig.~\ref{fig:eps}b).  Thus we reach the same conclusion as the previous section, that a temporally confined state will exist between inversion symmetric PTCs provided that the parameter $\theta$ takes a different sign in each crystal.  The confined mode is `topologically protected' in the sense that it doesn't matter how we modify the modulation between the end points, the temporally localised mode will always be present and satisfy the dispersion relation (\ref{eq:edge-dispersion}).  It is worth noting that in real systems, an instantaneous temporal change in permittivity is not possible, hence this Dirac theory may be more useful for describing experiments.

\section{Temporal Localisations in dispersive media}
%
%
\begin{figure}
    \centering
    \includegraphics[width=\linewidth]{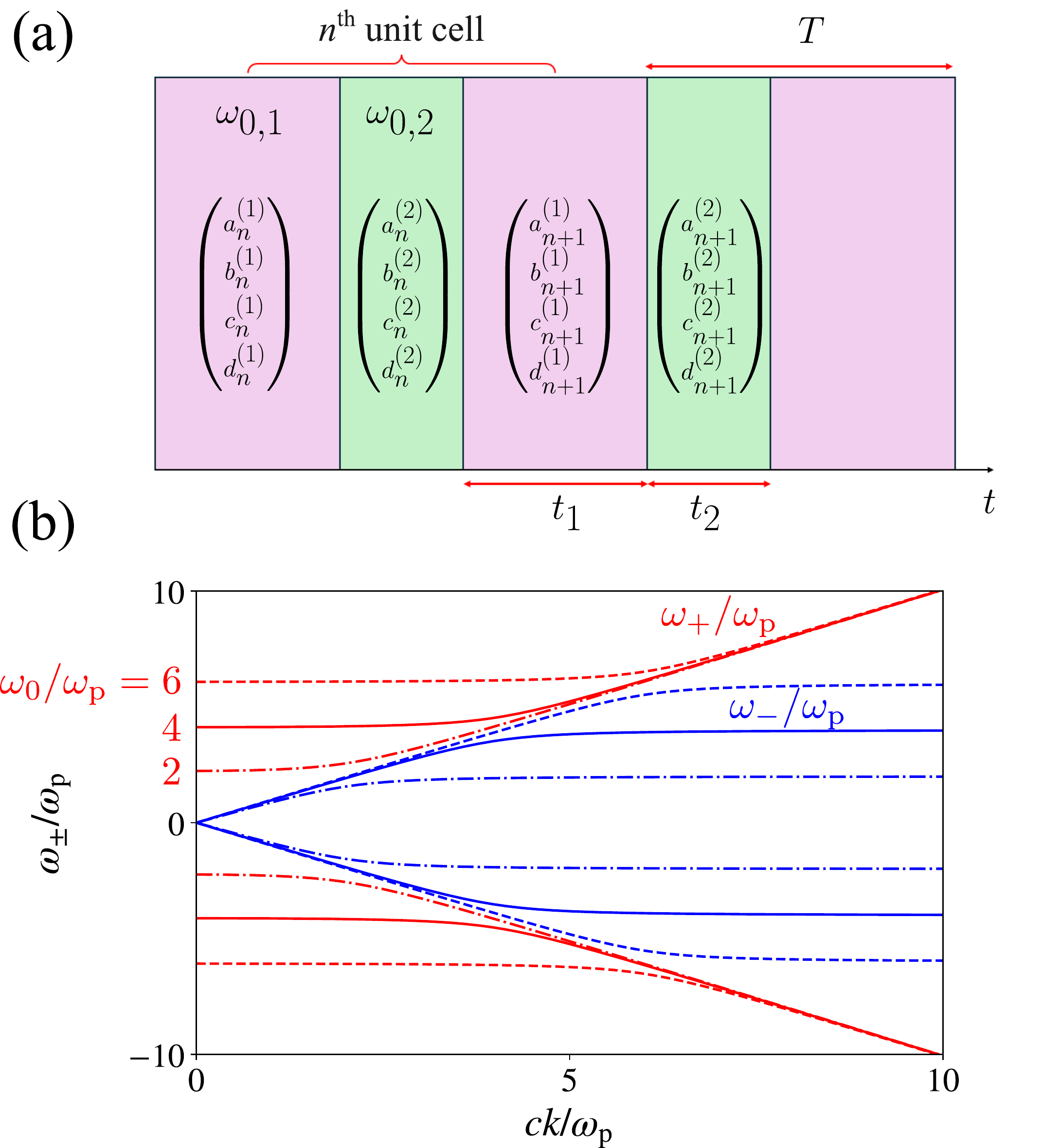}
    \caption{\textbf{Dispersive time--modulated medium:} (a) The analogue of Fig.~\ref{fig:non_disp_system}b, for a dispersive medium (assuming Lorentzian response), where the resonance frequency $\omega_0$ is assumed to be modualted as a step function, varying from $\omega_{0,1}$ to $\omega_{0,2}$ for respective intervals $t_1$ and $t_2$. The dispersion relation in this system splits into two branches, being quadruple valued for a fixed $k$.  In applying the transfer matrix we therefore must consider a field vector containing 4 entries, $a_n^{1,2}$, $b_n^{1,2}$, $c_n^{1,2}$, $d_n^{1,2}$. These are defined in equation (\ref{eq:4-frequency-notation}). (b) Dispersion relation (\ref{eq:lorentzian-dispersion}) connecting the oscillation frequency $\omega_{\pm}$ and wavevector $k$, showing the four branches of the dispersion relation that enter the transfer matrix (\ref{eq:transfer-unit-disp}).}
    \label{fig:disp_ptc}
\end{figure}
%
%
\begin{figure*}
    \centering
    \includegraphics[width=0.75\linewidth]{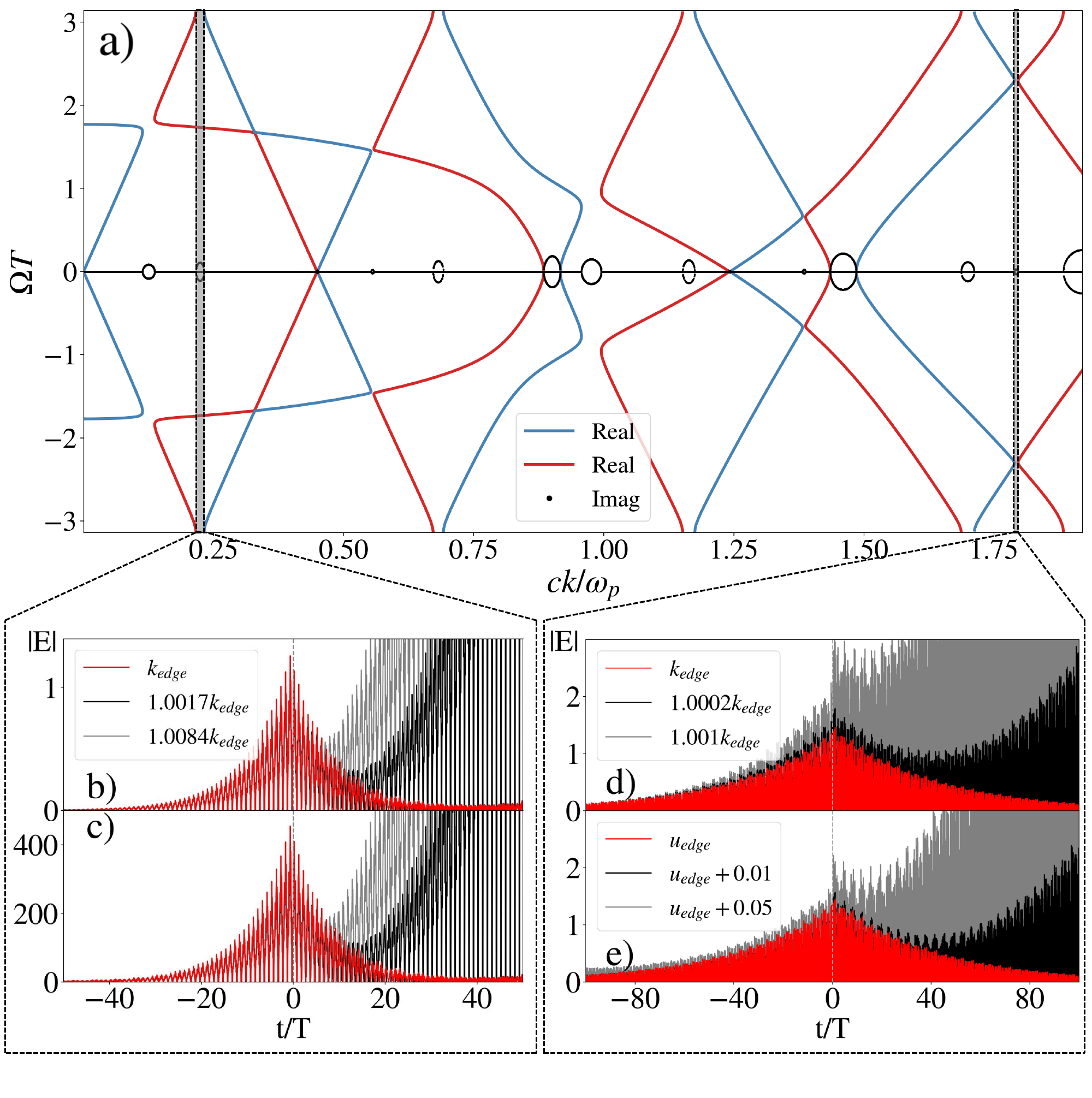}
    \caption{\textbf{Temporal Localisations in a PTC with Lorentzian dispersion.} a) Shows the dispersion diagram for the abruptly varying PTC in Fig. \ref{fig:disp_ptc} with parameters $\omega_p=8\times10^{13}$, $\omega_{0,1}=1.5\omega_p$, $\omega_{0,2}=2.5\omega_p$, $T=2\times10^{-13}$. We alternate the colours of the bands to make them easily distinguishable. We see 2 types of bandgaps in this system: complete bandgaps which span the whole Brillouin zone and form from avoided crossings within the zone, and incomplete bandgaps which form at the Brillouin zone centre and edges. Examples of incomplete and complete gaps are highlighted in grey. b) and c) illustrate the temporally localised state present at $k=0.224\omega_p/c$ in the highlighted incomplete gap. In both panels, the red plot represents the specific $k$ value at which the localisation occurs ($k_{edge}$), whilst the grey and black plots show how the state vanishes as we inject the source with small shifts in $k$. b) shows this for the specific input vector given by condition \ref{incomplete_edge} and c) shows this for a general input vector (1,1,1,1). We see for incomplete gaps, the temporal localisations exist for a strict $k$ value and any source vector. We clearly see the coupling to the high frequency propagating mode in the localised state after the switch. d) and e) illustrate the temporal localisation present at $k=1.79\omega_p/c$ in the highlighted complete gap. In both panels, the red plot shows the localised state at $k_{edge}$ for a source vector given by condition \ref{complete_edge} ($u_{edge}$). The black and grey plots in d) show the effects of small shifts in $k$ and in e) they show the effects of small shifts to the input vector (0.01 added to each component (black) and 0.05 added to each component (grey)). These demonstrate how the complete gap localisations are highly sensitive and only exist at $k_{edge}$ with a source given by $u_{edge}$.}
    \label{fig:disp_disp}
\end{figure*}

The previous sections have served to establish the link between the existence of temporal localisations and topological invariants in periodically modulated, \emph{non}--dispersive media.  But, as emphasized in previous discussions of time--varying media (e.g.~\cite{horsley2023eigenpulses,Galiffi_2022}), dispersion is rarely negligible in experiments where the permittivity is changed significantly.  For example, microwave implementations (e.g.~\cite{Hooper2025Eigenchannels}) often make use of voltage induced shifts in an LCR resonance, and at optical frequencies~\cite{harwood2025spacetime} it is typical to work around the epsilon near zero frequency of e.g. a conducting oxide, where the material is extremely sensitive to frequency.  In this section we will adapt the arguments given in the previous two section to the case of a time--modulated, dispersive medium, given in Fig \ref{fig:disp_ptc}a).   As we shall see, dispersion alters the picture dramatically.

\paragraph*{Time--modulated dispersive response:}  We take the simple case of a material with a time--modulated resonant frequency $\omega_0(t)$.  As earlier in Eq. (\ref{eq:time-helmholtz}), the electric polarization is assumed to be along a fixed direction $\boldsymbol{P}=P\boldsymbol{e}_{z}$ and its amplitude obeys the equation for a damped harmonic oscillator with a time--varying resonance frequency
\begin{equation}
    \frac{{\rm d}^2P(t)}{{\rm d}t^2} + \gamma \frac{{\rm d} P(t)}{{\rm d}t} + \omega_0^2(t) P(t) = \varepsilon_0 \omega_{\rm p}^2 E(t),
    \label{lorentz}
\end{equation}
where $\omega_{\rm p}^2=n_{\rm e}q^2/\varepsilon_0 m$ is the plasma frequency for charge carriers of density $n_{\rm e}$, charge $q$, and mass $m$.  We take the background permittivity and permeability to be unity. As $\omega_0$ varies in time, the dispersion relation of the coupled system changes as illustrated in Fig \ref{fig:disp_ptc}b). In addition to this equation for the polarization we also have the Maxwell equations governing the electric and magnetic fields
\begin{align}
    \frac{{\rm d} E}{{\rm d} t}&=-\varepsilon_0^{-1}\frac{{\rm d} P}{{\rm d} t}+{\rm i}ck \eta_0H\nonumber\\
    \frac{{\rm d} \eta_0H}{{\rm d} t}&={\rm i}ckE,\label{eq:field-dynamics}
\end{align}
where $\eta_0=\mu_0 c$ is the free space impedance.  We can combine the dynamics of the field (\ref{eq:field-dynamics}) and polarization (\ref{lorentz}) in a single first order differential equation
\begin{align}
    \frac{{\rm d}}{{\rm d}\mathcal{T}}\left(\begin{matrix}E\\{\rm i}\eta_0 H\\\varepsilon_0^{-1}P\\\Pi\end{matrix}\right)&=\left(\begin{matrix}0&w&0&-1\\-w&0&0&0\\0&0&0&1\\1&0&-w_0^2(\mathcal{T})&-g\end{matrix}\right)\left(\begin{matrix}E\\{\rm i}\eta_0 H\\\varepsilon_0^{-1}P\\\Pi\end{matrix}\right)\nonumber\\
    &=\Gamma(\mathcal{T})\,\left(\begin{matrix}E\\{\rm i}\eta_0 H\\\varepsilon_0^{-1}P\\\Pi\end{matrix}\right)\label{eq:disp-diff}
\end{align}
where $\mathcal{T}=\omega_{\rm p}t$, $w=ck/\omega_{\rm p}$, $g=\gamma/\omega_{\rm p}$, and $w_0=\omega_0/\omega_{\rm p}$, and $\Pi=\varepsilon_0^{-1}\partial_{\mathcal{T}}P$.  Importantly, $E$, $H$, $P$, and $\partial_{t}P$ are continuous across a temporal boundary, and as described in e.g. \cite{Solis:21, Dixon_2026} the $4\times4$ matrix governing time evolution suggests a four-way frequency splitting at any temporal interface.

\paragraph*{The transfer matrix in a dispersive medium:}  To obtain analytic results, we set the damping to zero ($g=0$), reducing the main diagonal in the matrix in Eq. (\ref{eq:disp-diff}) to zero.  Variants of this model have previously been explored within time-varying media~\cite{Solis:21, PhysRevA.111.033507, Dixon_2026, PhysRevLett.130.203803}.  As shown in~\cite{Dixon_2026}, the physics of a time-varying system is highly dependent on the precise implementation of the modulation.  As described above, here we choose a time--modulation of the resonance frequency of the material where the resonance frequency changes abruptly between two values, $\omega_{0,1}$ and $\omega_{0,2}$ as indicated in Fig.~\ref{fig:disp_ptc}a).

%
%
\begin{figure*}
\includegraphics[width=0.8\linewidth]{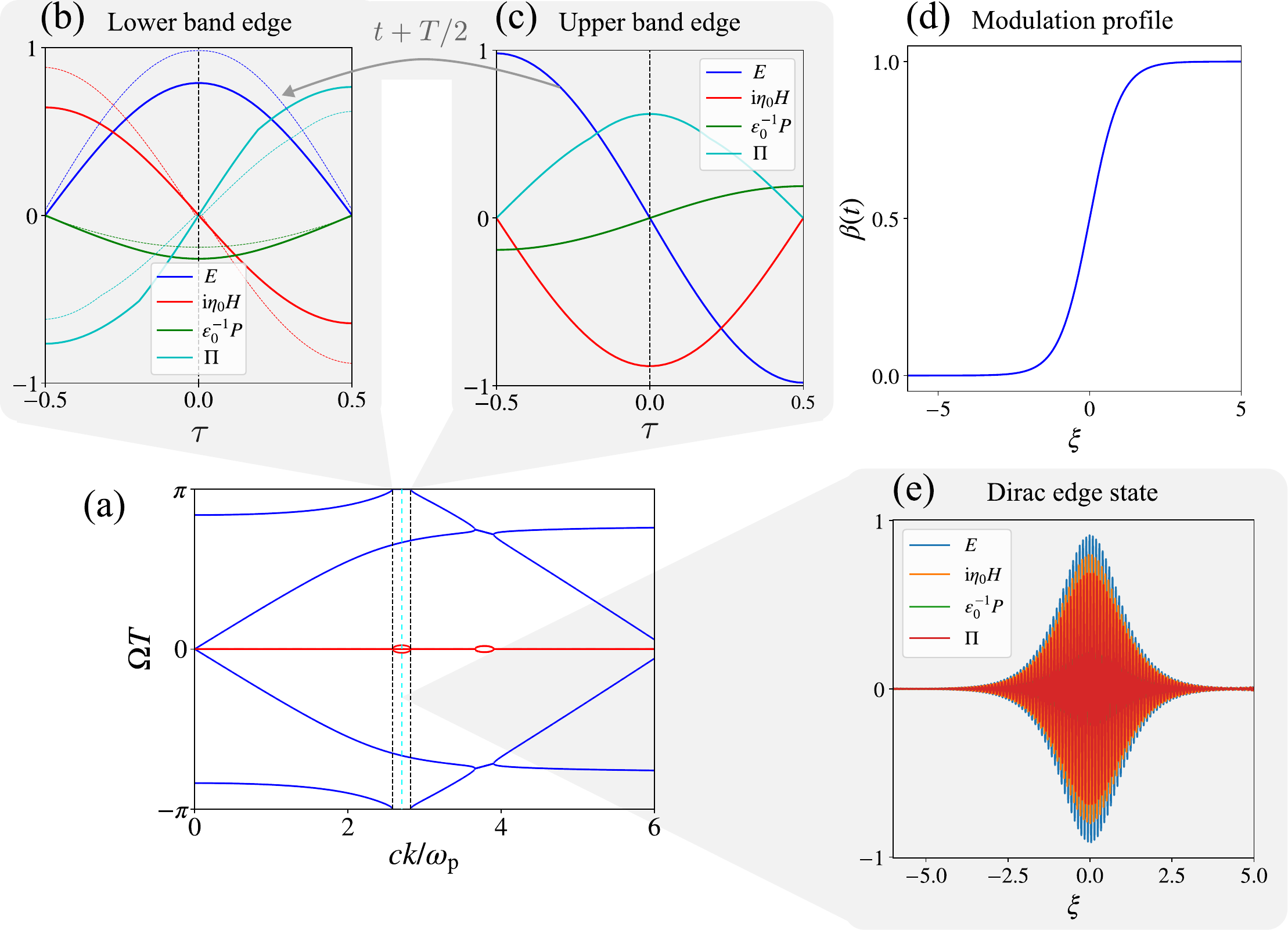}
    \caption{\textbf{Effective Dirac equation in dispersive media:}  In a periodically time--modulated medium, described by the Lorentz model, as in Fig.~\ref{fig:disp_disp} (a) the dispersion relation $\Omega(k)$ has four branches, ${\rm Re}[\Omega]$ shown in blue, and ${\rm Im}[\Omega]$ shown in red.  The resonance frequency is piecewise modulated between $\omega_{0,1}=2.1\omega_{\rm p}$ and $\omega_{0,2}=2.8\omega_{\rm p}$ for the time intervals $t_{1}=0.4T$ and $t_{2}=0.6T$.  The upper two panels (b,c) show the form of the eigenvectors of the transfer matrix within the unit cell, at the band edges, indicated in panel (a).  Grading the unit cell as described above Eq. (\ref{eq:lambda-vals}) with the function $\beta$ governing the shift in the unit cell, the effective Dirac equation (\ref{eq:effective-dirac-dispersive}) predicts a quasi--localisation state to be present when the modes at the zone boundary interchange their parity.  \label{fig:dispersive-dirac}}
\end{figure*}

The eigenvalues of the matrix $\Gamma$ defined in (\ref{eq:disp-diff}) tell us the dispersion relation in each interval of the modulation shown in Fig.~\ref{fig:disp_ptc}.  These four eigenvalues are the imaginary unit times the frequency of oscillation, $\lambda=\pm {\rm i}w_{\pm}=\pm{\rm i}\omega_{\pm}/\omega_{\rm p}$, where
\begin{equation}
    w_{\pm}^{2}=\frac{1}{2}\left(w_0^2+w^2+1\pm\sqrt{(w_0^2+w^2+1)^2-4w^2w_0^2}\right).\label{eq:lorentzian-dispersion}
\end{equation}
The corresponding left $\langle\bar{\lambda}|$ and right $|\lambda\rangle$ eigenvectors are 
\begin{align}
    |\lambda\rangle&=\sqrt{\frac{\lambda^2(\lambda^2+w_0^2)}{2(\lambda^4-w^2w_0^2)}}\left(\begin{matrix}1\\[2pt]-\frac{w}{\lambda}\\[2pt]-\left(1+\frac{w^2}{\lambda^2}\right)\\[2pt]-\lambda\left(1+\frac{w^2}{\lambda^2}\right)\end{matrix}\right)\nonumber\\
        \langle\bar{\lambda}|&=\sqrt{\frac{\lambda^2(\lambda^2+w_0^2)}{2(\lambda^4-w^2w_0^2)}}\left(\begin{matrix}1&\frac{w}{\lambda}&\frac{w_0^2}{\lambda^2+w_0^2}&-\frac{\lambda}{\lambda^2+w_0^2}\end{matrix}\right),\label{eq:dispersive-eigenvectors}
\end{align}
(the bar indicating that the left and right eigenvectors are not Hermitian conjugates, as the notation would otherwise suggest).  These vectors are normalized such that $\langle\bar{\lambda}_i|\lambda_j\rangle=\delta_{ij}$.  In terms of these eigenvectors (\ref{eq:dispersive-eigenvectors}) we can write the transfer matrix for e.g. propagation over a time interval $\mathcal{T}_1=\omega_{\rm p}t_1$ as the matrix exponential
\begin{equation}
    M_{1}={\rm e}^{\Gamma_{1}\mathcal{T}_1}=\sum_{n=1}^{4}{\rm e}^{\lambda_{n}^{(1)}\mathcal{T}_1}|\lambda_{n}^{(1)}\rangle\langle\bar{\lambda}^{(1)}_{n}|,
\end{equation}
where the superscripts indicate the resonance frequency, as shown in Fig.~\ref{fig:disp_ptc}a), and the subscripts label the four eigenvalues and corresponding eigenvectors.  The transfer matrix for the full unit cell shown in Fig.~\ref{fig:disp_ptc}a) is thus
\begin{align}
    M&={\rm e}^{\Gamma_2 \mathcal{T}_2/2}M_{1}{\rm e}^{\Gamma_2 \mathcal{T}_2/2}\nonumber\\
    &=\sum_{n,m}M_{nm}|\lambda_{n}^{(2)}\rangle\langle\bar{\lambda}_{m}^{(2)}|,\label{eq:4x4-transfer-matrix}
\end{align}
where $\mathcal{T}_{2}=\omega_{\rm p}t_2$ and $M_{nm}={\rm e}^{\frac{1}{2}(\lambda_{n}^{(2)}+\lambda_{m}^{(2)})\mathcal{T}_2}\langle\bar{\lambda}_{n}^{(2)}|M_{1}|\lambda_{m}^{(2)}\rangle$.  We can thus expand the fields within the basis vectors of the second medium as follows
\begin{equation}
    \left(\begin{matrix}E_n\\{\rm i}\eta_0 H_n\\\varepsilon_0^{-1}P_n\\\Pi_n\end{matrix}\right)=a_{n}^{(2)}|\lambda_{1}^{(2)}\rangle+b_{n}^{(2)}|\lambda_{2}^{(2)}\rangle+c_{n}^{(2)}|\lambda_{3}^{(2)}\rangle+d_{n}^{(2)}|\lambda_{4}^{(2)}\rangle,\label{eq:4-frequency-notation}
\end{equation}

where in both media we order the eigenvalues as follows: $\lambda_{1}=-{\rm i}w_{+}$, $\lambda_{2}={\rm i}w_{+}$, $\lambda_{3}=-{\rm i}w_{-}$, and $\lambda_{4}={\rm i}w_{-}$. Combining Eqns. (\ref{eq:4x4-transfer-matrix}) and (\ref{eq:4-frequency-notation}) we obtain the transfer matrix for a single temporal unit cell of the modulation.
\begin{equation}
    \begin{pmatrix}
        a_{n+1}^{(2)} \\ b_{n+1}^{(2)} \\ c_{n+1}^{(2)} \\ d_{n+1}^{(2)}
    \end{pmatrix} = \begin{pmatrix}
        M_{11} & M_{12} & M_{13} & M_{14} \\
        M_{12}^* & M_{11}^* & M_{14}^* & M_{13}^* \\
        M_{31} & M_{32} & M_{33} & M_{34} \\
        M_{32}^* & M_{31}^* & M_{34}^* & M_{33}^*
    \end{pmatrix} \begin{pmatrix}
        a_{n}^{(2)} \\ b_{n}^{(2)} \\ c_{n}^{(2)} \\ d_{n}^{(2)}
    \end{pmatrix}.\label{eq:transfer-unit-disp}
\end{equation}
As discussed in the non--dispersive case (above Eq. (\ref{eq:symmetry})), symmetry under combined complex conjugation and positive/negative frequency interchange means that each $2\times2$ block of the transfer matrix is left unchanged after conjugation and swapping of rows and columns.  We have imposed this symmetry in Eq. (\ref{eq:transfer-unit-disp}).  There are two additional symmetries, just as in a non--dispersive medium the product of all the eigenvalues, e.g. $\exp(\pm{\rm i}w_{\pm}\mathcal{T}_{1})$ equal unity for each transfer matrix and thus, for any product of such matrices, ${\rm det}[M]=1$.  The time inversion symmetry of the unit cell also leads to the analogue of Eq. (\ref{eq:inversion-symmetry})
\begin{equation}
    \left[\left(\begin{matrix}\sigma_{x}&0\\0&\sigma_{x}\end{matrix}\right)M\right]^2=1_{4},
\end{equation}
which tells us that a permutation of the rows of the transfer matrix (\ref{eq:transfer-unit-disp}) is a $4\times4$ square root of the identity matrix.  Compared to the $2\times2$ non--dispersive case, there are many more non--trivial roots ($2^{4}-2=14$ versus $2^{2}-2=2$).

We use Eq. (\ref{eq:4x4-transfer-matrix}) to compute the unit cell transfer matrix and find the eigenvalues $\Omega_{n}$ and eigenvectors $|\Omega_n\rangle$ as we did in the non--dispersive case (\ref{floquet}).   The dispersion diagram is given in Fig. \ref{fig:disp_disp}a, showing several important, general features.  For each value of $k$ there are typically two modes presents in the system, a high frequency mode and a low frequency one.  The avoided crossings between these modes cause bandgaps to open up within the Brillouin zone.  These gaps where all modes either grow or decay in time are \emph{complete} bandgaps.  In addition, we have bandgaps at the zone boundary and zone centre.  These are \emph{incomplete} gaps, where only the high frequency mode grows/decays in time.  This structure generally makes the temporal localisations much more subtle to observe.

\paragraph*{Temporal Localisations:}  As discussed above, localised states in a time modulated system are parametrically amplified waves that, at a special value of the wavevector within a band gap, become time reversed, undergoing a parametric absorption process.  When dispersion can be neglected, there are only two modes within the medium.  This means that, so long as condition (\ref{reflection}) is satisfied then any growing mode in crystal 1 will be transformed into a decaying mode in crystal 2, precisely equivalent to the topological protection discussed for edge states in 1D spatial crystals. 

The situation is different once we include dispersion.  Now we have four modes supported in the medium.  Unlike a spatial crystal, where the edge state is a particular combination of modes confined to an interface, we are now talking about a particular input combination of the electric, magnetic, polarisation, and time derivative of polarisation that is amplified in the first medium, before being time reversed in the second.  Although topological arguments can guarantee the existence of such a temporal localisations, their practical realisation thus generally requires a fine tuning of the input fields, inevitably leading to some residual parametric amplification after the transition between modulations.  This difference in character makes temporal localisations much more difficult to investigate, or use.  We now explore the existence of these temporal localisations in the medium defined by the dispersion relation (\ref{eq:lorentzian-dispersion}).

Within the complete gaps (not at the zone boundary, see Fig.~\ref{fig:disp_disp}a) both eigenvectors of the transfer matrix grow/decay with time.  A temporal localisation will be present when some combination of the amplified fields, $|\Omega_{1}^{(1)}\rangle$ and $|\Omega_{3}^{(1)}\rangle$, in crystal 1, equal some combination of the decaying fields, $|\Omega_{2}^{(2)}\rangle$ and $|\Omega^{(2)}_{4}\rangle$, in crystal 2
\begin{equation}
    \alpha |\Omega_{1}^{(1)}\rangle+\beta |\Omega_{3}^{(1)}\rangle = \gamma |\Omega_{2}^{(2)}\rangle + \delta |\Omega^{(2)}_{4}\rangle.
    \label{complete_edge}
\end{equation}
This is a homogeneous system of four equations for four unknowns $\alpha$, $\beta$, $\gamma$, and $\delta$ and has a solution only when the determinant of the matrix containing the components of the vectors $|\Omega_{n}^{(1,2}\rangle$ vanishes.  We numerically determined points in complete band gaps where this condition is fulfilled and examples of such a temporally localised state are shown in Fig. \ref{fig:disp_disp}d,e. We find many of the complete gaps, particularly at lower values of $k$ that do not support any localised states. As (\ref{complete_edge}) suggests, these states only exist for a highly specific tuning of conditions. Panels d and e show how the system very quickly tends towards parametric amplification when tiny shifts in the $k$ vector (Fig.~\ref{fig:disp_disp}d) and input fields (Fig.~\ref{fig:disp_disp}e) are made.

Fig.~\ref{fig:disp_disp}a also shows that there are incomplete gaps at the edge of the Brillouin zone, at values of $k$ where the two lower modes propagate, while the two upper modes grow or decay with time.  In this case, for some field injected at an earlier time in crystal 1, we assume the growing mode $|\Omega_{1}^{(1)}\rangle$ will dominate by the time the modulation is switched to crystal 2.   In these incomplete gaps we classify a temporal localisation as being a mode where the parametric amplification is `turned off'.  We thus demand
\begin{equation}
    \alpha |\Omega_{1}^{(1)}\rangle = \beta |\Omega_{2}^{(2)}\rangle + \gamma |\Omega_{3}^{(2)}\rangle + \delta |\Omega_{4}^{(2)}\rangle.
    \label{incomplete_edge}
\end{equation}
where $|\Omega_{3}^{(2)}\rangle$ and $|\Omega_{4}^{(2)}\rangle$ are the propagating modes in crystal 2.  Again, this homogeneous system of equations can be solved by requiring a vanishing determinant. Examples of such a temporal localisations are shown in Fig. \ref{fig:disp_disp}b,c in the first incomplete gap. Unlike their complete gap counterparts, (\ref{incomplete_edge}) only puts strict limitations on the $k$ vector, whereby assuming the propagating modes are small compared to the amplification mode, we can recover a temporally localised state for any input field. We demonstrate this in Fig. \ref{fig:disp_disp}b,c. Both panels show the system quickly tends to parametric amplification with small shifts in $k$ vector, but panel c demonstrates the localisations remain when a general input vector is used.

\paragraph*{Topology and the Dirac equation:} In the non--dispersive case, we found temporal localisations through imposing the boundary condition that the field decays in both directions away from the temporal interface, considering the limit of a vanishing temporal interval in which the medium becomes vacuum.  This leads to the simple requirement on the phases of the reflection coefficients given in Eq. (\ref{reflection}).  These phases are constrained by the Zak phase when there is time inversion symmetry in the unit cell.  In the dispersive case, there are two branches of the dispersion relation, doubling the number of waves of fixed $k$ shown in Fig.~\ref{fig:non_disp_system}a.

This doubling of the degrees of freedom changes the boundary conditions in the temporal gap shown in Fig.~\ref{fig:non_disp_system}a.  The positive frequency amplitudes form a two component vector, which is related to the vector of negative frequency amplitudes at $t=\Delta$ by a $2\times2$ `reflection' matrix $\Gamma_{2}$ and similarly, with the sign of the frequency reversed, for the temporal boundary at $t=0$ , where the `reflection' matrix is $\Gamma_1$.  Demanding both conditions are fulfilled leads to an analogue of Eq. (\ref{reflection}), with the requirement that must be fulfilled by temporal localisations in dispersive media being
\begin{equation}
    {\rm det}\left[1_{2}-\Gamma_{1}\cdot\Gamma_{2}\right]=0,
\end{equation}
which not only constrains the eigenvalues (phases) of $\Gamma_{1,2}$, but also the eigenbasis.  In the non--dispersive case, inversion symmetry constrains the parity of the modes at the zone boundary and, via Eq. (\ref{eq:jr-edge-state}), the topological inevitability of a temporal localisation.  However, the complete gaps shown in Fig.~\ref{fig:disp_disp} do \emph{not} occur at the Brillouin zone boundary.  \emph{There is thus no simple symmetry of these modes that guarantees the existence of the temporal localisation in these complete gaps}.  Nevertheless, as panels d and e of Fig.~\ref{fig:disp_disp} show, localisations can exist.  As explained above, observing these requires a careful tuning of the input electric field, magnetic field, polarization, and time derivative of the polarization, otherwise only parametric amplification will be observed.  Practically this may be very difficult to do.

Meanwhile, the gaps that do occur at the zone boundary are \emph{incomplete gaps}, there being a propagating mode at the same value of wave--vector $k$.  In general this means that temporally localised states in these incomplete gaps are coupled to propagating modes and thus do not decay to zero at infinity.   For a slowly varying modulation we can write down an effective Dirac equation, as we did in the non--dispersive case.  We expand the field in terms of opposite parity functions, representing the modes at the edge of the zone (see Fig.~\ref{fig:dispersive-dirac}b,c), the components of which will have either even or odd spatial parity within the unit cell
\begin{align}
    \left(\begin{matrix}E\\{\rm i}\eta_0 H\\\epsilon_0^{-1}P\\\Pi\end{matrix}\right)&=c_{\rm e}(\xi)\left(\begin{matrix}E_{\rm e}\\{\rm i}\eta_0 H_{\rm o}\\\epsilon_0^{-1}P_{\rm e}\\\Pi_{\rm o}\end{matrix}\right)+c_{\rm o}(\xi)\left(\begin{matrix}E_{\rm o}\\{\rm i}\eta_0 H_{\rm e}\\\epsilon_0^{-1}P_{\rm o}\\\Pi_{\rm e}\end{matrix}\right)\nonumber\\[5pt]
    &=c_{\rm e}(\xi)|\psi_{\rm e}(\tau)\rangle+c_{\rm o}(\xi)|\psi_{\rm o}(\tau)\rangle.\label{eq:effective-dirac-dispersive}
\end{align}
where we have used the same `slow' $\xi$ and `fast' $\tau$ dimensionless variables as in Eq. (\ref{eq:dirac-expansion}).  Inserting this ansatz for the field into the equation of motion (\ref{eq:field-dynamics}), taking inner products with respect to the even and odd states, and setting products of opposite parity functions to zero, we have the counterpart of Eq. (\ref{eq:v-lambda-def})
\begin{equation}
    \eta\frac{{\rm d}}{{\rm d}\xi}\left(\begin{matrix}c_{\rm e}\\c_{\rm o}\end{matrix}\right)=\left(\begin{matrix}0&\lambda_{\rm o}(\xi)-v\\\lambda_{\rm e}(\xi)+v&0\end{matrix}\right)\left(\begin{matrix}c_{\rm e}\\c_{\rm o}\end{matrix}\right),\label{eq:effective-dirac-dispersive}
\end{equation}
where we've normalized the basis over the temporal unit cell such that $\int_0^{1}\langle\psi_{\rm e,o}|\psi_{\rm e,o}\rangle\,{\rm d}\tau=1$, and defined the quantities
\begin{align}
    v&=\int_0^{1}\langle\psi_{\rm e}|\frac{{\rm d}}{{\rm d}\tau}|\psi_{\rm o}\rangle\,{\rm d}\tau\nonumber\\
    \lambda_{\rm o,e}(\xi)&=\omega_{\rm p}T\int_0^{1}\langle\psi_{\rm e,o}|\Gamma(\xi,\tau)|\psi_{\rm o,e}\rangle\,{\rm d}\tau.
\end{align}
As in previous sections, we define the modulation such that it shifts by half a period over a single modulation cycle.  To do this we write the matrix appearing in Eq. (\ref{eq:disp-diff}) as $\Gamma(\xi,\tau)=\Gamma(-\infty,\tau)+\beta(\xi)[\Gamma(-\infty,\tau+1/2)-\Gamma(-\infty,\tau)]$.  We define the basis states such that $|\psi_{\rm e}(\tau+1/2)\rangle=|\psi_{\rm o}(\tau)\rangle$, which is approximately true for the eigenvectors of the transfer matrix shown in Fig.~\ref{fig:dispersive-dirac}.  With these assumptions, the temporal dependence of the functions $\lambda_{\rm o,e}$ equals
\begin{align}
    \lambda_{\rm e}(\xi)&=\lambda_{\rm e}(-\infty)-2\beta(\xi)\langle\lambda\rangle\nonumber\\
    \lambda_{\rm o}(\xi)&=\lambda_{\rm o}(-\infty)-2\beta(\xi)\langle\lambda\rangle,\label{eq:lambda-vals}
\end{align}
where $\langle\lambda\rangle=\frac{1}{2}[\lambda_{\rm e}(-\infty)+\lambda_{\rm o}(-\infty)]$.  As in the non--dispersive case, a Jackiw--Rebbi edge state will exist provided that the matrix on the right hand side of Eq. (\ref{eq:effective-dirac-dispersive}) is proportional to the Pauli matrix $\sigma_{x}$.  This edge state will then exist, independent of the exact form of the function $\beta$.  This requires that
\begin{equation}
v=\frac{1}{2}\left(\lambda_{\rm o}(-\infty)-\lambda_{\rm e}(-\infty)\right),
\end{equation}
which defines the dispersion relation of the edge state.  These edge states have the functional form
\begin{equation}
    \left(\begin{matrix}c_{\rm e}\\c_{\rm o}\end{matrix}\right)=\frac{1}{\sqrt{2}}\left(\begin{matrix}1\\\pm1\end{matrix}\right)\exp\left(\pm\frac{2\langle\lambda\rangle}{\eta}\int^{\xi}\left[\frac{1}{2}-\beta(\xi')\right]{\rm d}\xi'\right).\label{eq:jackiw-dispersive}
\end{equation}
As shown in Fig.~\ref{fig:dispersive-dirac}e, we can numerically find these modes in gaps where the parity of the modes changes across the gap.  Again, temporal localisations are rather unlike their spatial equivalent, and either sign can be taken in Eq. (\ref{eq:jackiw-dispersive}), the mode either reaching a maximum or minimum between .  Note that, being an incomplete gap, the form of the Jackiw--Rebbi state (\ref{eq:jackiw-dispersive}) relies on the large separation of timescales we used in its derivation.  Outside of this regime, there will always be coupling to the propagating solutions in the gap, which will become more significant as the switching time between the two modulation schemes is reduced.  One such state is shown in Fig.~\ref{fig:disp_disp}b,c, where the modulation scheme is switched abruptly, and oscillations in the field are evident after the switch.  The amplitude of these oscillations depend on the modulation contrast and model of the time dependence~\cite{Dixon_2026}.

\section{Summary and Conclusions}

In this work we have re--examined the concept and theory of topological protected, temporally localised states in time--varying media.  We began by reviewing the theory of temporal localisations in non--dispersive time--varying media, connecting the boundary conditions of the parametrically amplified waves to the Zak phase and the existence of temporal localisations, noting that for temporal modulations there is nothing that prevents us observing either temporal localisations or `anti--localisations'.  We showed that an effective Dirac equation governs the adiabatic evolution of the wave as the modulation is slowly modified from one scheme to another.  The sign of the mass in this Dirac equation is dictated by the parity of the two modes at the zone boundary, changing sign if their parity is interchanged.  We thus obtain the temporal analogue of Jackiw--Rebbi edge states when a modulation is slowly graded to interchange the parity of the modes at the zone boundary.

Temporal modulations of non--dispersive media thus---besides the peculiarity of temporal boundary conditions---follow the same theory as edge states between spatially modulated media.  Yet, typical experiments involve media that are fundamentally dispersive.  Dispersion is a crucially important and fundamentally different ingredient in photonic time crystals.  We considered the simplest case of a Lorentzian model and found the system typically displays two types of momentum bandgaps, complete and incomplete.  The complete bandgaps occur within the Brillouin zone and lack any definite mode parity, preventing any simple condition for the existence of temporal localisations in these gaps.  In fact, these localised states can only be observed if a specific electric, magnetic, and polarization field is prepared as the initial state, otherwise we simply observe parametric amplification, something we confirmed numerically.  This makes these states challenging to observe and extremely delicate to perturbations, in stark contrast to the case of topological interface states between spatially periodic media. 

For the incomplete gaps at the zone boundary, we found that it is possible---as in the non--dispersive case---to write a Dirac theory for the case of a slow change in modulation that shifts the unit cell by half a period.  Again, the interchange of the parity of the modes at the zone boundary governs the existence of a temporal localisation.  However, being an incomplete gap, there is generally coupling to propagating modes at the same value of wave--vector $k$, which means that when the assumption of adiabaticity breaks down there will generally be oscillations generated by the transition, that do not decay at infinity.  Again, this is a far cry from the spatial case where the existence of confined states is guaranteed by topology.

\begin{acknowledgments}
BD, CMH, SARH, and IRH acknowledge financial and organizational support from the META4D Program Grant (EP/Y015673/1).  SARH acknowledges additional support through the EPSRC grant ``Photon management in dynamic complex scattering media'' (EP/Z535928/1). BD and CMH acknowledge financial support from the Engineering and Physical Sciences Research Council (EPSRC) of the UK via the Exeter University Physics DTP.
\end{acknowledgments}

\bibliography{bib}

\end{document}